\pdfoutput=1
\documentclass[conference]{IEEEtran}
\IEEEoverridecommandlockouts
\usepackage{cite}
\usepackage{balance}
\usepackage{amsmath,amssymb,amsfonts,amsthm}
\usepackage{graphicx}
\usepackage{textcomp}
\usepackage{xcolor}
\usepackage{tikz}
\usetikzlibrary{shapes,shapes.geometric,arrows,positioning,decorations.pathreplacing,calc,fit}
\usepackage{algorithm}
\usepackage{algpseudocode}
\usepackage{colortbl}
\usepackage{array}
\usepackage{siunitx}
\usepackage{booktabs}
\usepackage[left=1.608cm,right=1.608cm,top=1.8cm]{geometry}
\def\BibTeX{{\rm B\kern-.05em{\sc i\kern-.025em b}\kern-.08em
    T\kern-.1667em\lower.7ex\hbox{E}\kern-.125emX}}
\makeatletter\renewcommand{\fnum@figure}{Fig. \thefigure}\makeatother
\usepackage[acronym]{glossaries}
\newacronym{OFDM}{OFDM}{orthogonal frequency division multiplexing}
\newacronym{CP}{CP}{cyclic prefix}
\newacronym{JCAS}{JCAS}{joint communication and  radar sensing}
\newacronym{QAM}{QAM}{quadrature amplitude modulation}
\newacronym{MUSIC}{MUSIC}{multiple signal classification}
\newacronym{ESPRIT}{ESPRIT}{estimation of signal parameters via rotational invariance technique}
\newacronym{CS}{CS}{compressive sensing}
\newacronym{FPS}{FPS}{Fourier projection-slice}
\newacronym{LMMSE}{LMMSE}{linear minimum mean square error}
\newacronym{LS}{LS}{least square }
\newacronym{MMSE}{MMSE}{minimum mean square error}
\newacronym{CE}{CE}{channel estimation}
\newacronym{RMSE}{RMSE}{root mean square error}
\newacronym{TDD}{TDD}{Time Division Duplexing}
\newacronym{FDD}{FDD}{Frequency Division Duplexing}
\newacronym{UL}{UL}{Uplink}
\newacronym{DL}{DL}{deep learning}
\newacronym{BS}{BS}{base station}
\newacronym{MRC}{MRC}{Maximum Ratio Combining}
\newacronym{CSI}{CSI}{channel state information}
\newacronym{ACI}{ACI}{adjacent channel interference}
\newacronym[longplural={user equipments}]{UE}{UE}{user equipment}
\newacronym{3GPP}{3GPP}{3rd generation partnership project }
\newacronym{LTE}{LTE}{long term evolution}
\newacronym{GT}{GT}{ground-truth}
\newacronym{SFT}{SFT}{sparse Fourier transform}
\newacronym{ED}{ED}{Energy Detection}
\newacronym{ASK}{ASK}{Amplitude-shift keying}
\newacronym{PSK}{PSK}{Phase-shift keying}
\newacronym{ZCP}{ZCP}{Zadoff-Chu precoding}
\newacronym{ISM}{ISM}{industrial scientific and medical}
\newacronym{SNR}{SNR}{signal-to-noise ratio}
\newacronym{IDFT}{IDFT}{inverse discrete Fourier transform }
\newacronym{DFT}{DFT}{discrete Fourier transform }
\newacronym{IFFT}{IFFT}{inverse fast Fourier transform }
\newacronym{FFT}{FFT}{fast Fourier transform }
\newacronym{ISI}{ISI}{inter symbol interference}
\newacronym{ICI}{ICI}{inter carrier interference}
\newacronym{MIMO}{MIMO}{multiple input multiple output}
\newacronym{PAPR}{PAPR}{peak-to-average power ratio}
\newacronym{GLRT}{GLRT}{Generalized Likelihood Ratio Test}
\newacronym{i.i.d}{i.i.d}{independent and identically distributed}
\newacronym{PSNR}{PSNR}{peak signal to noise ratio}
\newacronym{AWGN}{AWGN}{additive white Gaussian noise}
\newacronym{ZCT}{ZCT}{Zaddof-Chu transform}
\newacronym{HPA}{HPA}{high power amplifier}
\newacronym{RFI}{RFI}{Radio Frequency Interferences}
\newacronym{2D}{2D}{two-dimensional}
\newacronym{1D}{1D}{one-dimensional}
\newacronym{MSE}{MSE}{mean square error}
\newacronym{BER}{BER}{bit error rate}
\newacronym{DCP}{DCP}{disciplined convex programming}

\newacronym{ISAC}{ISAC}{integrated sensing and communication}
\newacronym{ULA}{ULA}{uniform linear array}
\newacronym{HPSD}{HPSD}{Hermittian positive semidefinite}
\newacronym{SINR}{SINR}{signal to interference plus noise ratio}
\newacronym{SCA}{SCA}{successive convex approximation}
\newacronym{SDP}{SDP}{semidefinite programming}
\newacronym{CDF}{CDF}{cumulative distribution function}
\newacronym{NOMA}{NOMA}{non-orthogonal multiple access}
\newacronym{AoA}{AoA}{angle-of-arrival}
\newacronym{IoT}{IoT}{internet of things}
\newacronym{NLoS}{NLoS}{non-line-of-sight}
\newacronym{LoS}{LoS}{line-of-sight}
\newacronym{CFO}{CFO}{carrier frequency offset}
\newacronym{CPO}{CPO}{carrier phase offset}
\newacronym{SFO}{SFO}{sampling frequency offset}
\newacronym{STO}{STO}{sampling time offset}
\newacronym{ToF}{ToF}{time-of-flight}
\newacronym{SVM}{SVM}{support vector machine}
\newacronym{LR}{LR}{logistic regression}
\newacronym{RF}{RF}{random forest}
\newacronym{RSSI}{RSSI}{received signal strength indicator}
\newacronym{MISO}{MISO}{multiple input single output}
\newacronym{SIMO}{SIMO}{single input multiple output}
\newacronym{DAC}{DAC}{digital-to-analog converter}
\newacronym{ADC}{ADC}{analog-to-digital converter}
\newacronym{CIR}{CIR}{channel impulse response}
\newacronym{PCA}{PCA}{principal component analysis}
\newacronym{PLA}{PLA}{physical layer authentication}
\newacronym{DB}{DB}{distance bounding}
\newacronym{AP}{AP}{access point}
\newacronym{CFmMIMO}{CFmMIMO}{cell-free massive MIMO}
\newacronym{MA-CDB}{MA-CDB}{ multi-AP cooperative distance bounding}
\newacronym{MaMIMOSA}{MaMIMOSA}{massive multiple input multiple output system acquisition}
\newacronym{RTT}{RTT}{round-trip time}
\newacronym{ToA}{ToA}{time of flight}
\newacronym{UWB}{UWB}{ultra-wideband}
\newacronym{CU}{CU}{central unit}
\newacronym{RMS}{RMS}{root mean square}
\newacronym{CRLB}{CRLB}{Cramér-Rao lower bound}
\newacronym{Q-Q}{Q-Q}{quantile-quantile}
\newacronym{ROC}{ROC}{receiver operating characteristic}
\newacronym{i.i.d.}{i.i.d.}{independent and identically distributed}

\usepackage{todonotes}
\begin{document}

\title{Multi-AP Cooperative Distance Bounding\\in Cell-Free Massive MIMO Networks}

\author{\IEEEauthorblockN{Mamady  Delamou\IEEEauthorrefmark{1},
Luan  Chen \IEEEauthorrefmark{1},
El Mehdi  Amhoud \IEEEauthorrefmark{2},
Davy P. Gaillot \IEEEauthorrefmark{3},
E. P. Simon \IEEEauthorrefmark{3},
Arsenia  Chorti \IEEEauthorrefmark{1}\IEEEauthorrefmark{4}}
\IEEEauthorblockA{\IEEEauthorrefmark{1}ETIS UMR 8051, CY Cergy Paris University, ENSEA, CNRS, Cergy, France}
\IEEEauthorblockA{\IEEEauthorrefmark{2}College of Computing, Mohammed VI Polytechnic University, Ben Guerir, Morocco}
\IEEEauthorblockA{\IEEEauthorrefmark{3}Univ. Lille, CNRS, UMR 8520-IEMN, F-59155 Villeneuve d'Ascq, France}
\IEEEauthorblockA{\IEEEauthorrefmark{4}Barkhausen Institut, Dresden, Germany\\
{\{mamady.delamou, luan.chen\}@ensea.fr}}
}

\maketitle

\begin{abstract}
Distance bounding (DB) protocols enable a verifier to establish a provable upper bound on its physical distance to a prover by measuring the round-trip time of challenge-response exchanges. This paper introduces multi-access point 
(AP) cooperative distance bounding (MA-CDB), a security framework that exploits the distributed architecture of cell-free massive MIMO (CFmMIMO) networks to jointly verify the physical location of user equipments (UEs) against relay 
attacks. Each AP independently derives a distance bound from the time-of-arrival (ToA) estimate extracted from the channel impulse response (CIR) and the network fuses these bounds into a cooperative feasibility region via a weighted score test. The ranging error is modelled as exponentially distributed, with rate parameter derived from the Cram\'er-Rao lower bound and calibrated to real non-line-of-sight 
(NLoS) conditions. Three AP selection strategies are investigated: top-$K$ signal-to-noise ratio (SNR) outperforms SNR-threshold approach, which performs better than link diversity approach. Validation against the massive multiple input multiple output system acquisition (MaMIMOSA) sub-6~GHz dataset, collected on a university campus with heterogeneous indoor and outdoor UE deployments demonstrates that relay attackers are reliably detected across all scenarios. 
\end{abstract}


\section{Introduction}
\label{sec:intro}

The proliferation of proximity-based services such as contactless payment, keyless vehicle entry, access control and industrial automation has made the physical verification of device location a critical
security requirement. Without such verification, an adversary can mount a relay attack (also known as mafia fraud or wormhole attack~\cite{7740367,avoine2011security}), transparently forwarding protocol messages between a legitimate prover and a distant verifier, which tricks the distant verifier into misidentifying a remote prover as being physically nearby.
Such attacks are practical, require no cryptographic compromise and are notoriously difficult to counter through purely cryptographic  means.

The use of \gls{DB} protocols is the
primary countermeasure as they allow a verifier to establish a provable upper bound on its physical distance to a prover by measuring the \gls{RTT} of tightly timed challenge-response exchanges \cite{7464808, 7432025}. The bound relies on the physical constraint that signals propagate at most with the speed of light, making it impossible for a relay to forward a message without introducing additional delay proportional to the extra path length.

Towards the deployment of 6G networks, \gls{CFmMIMO} systems have emerged as a promising architecture providing uniform coverage, reduced interference and smaller \gls{SNR} variations~\cite{ngo2017cellfree,demir2021foundations,ammar2022survey}.
In CFmMIMO, a large number of geographically distributed \glspl{AP} jointly serve all \glspl{UE} over a shared fronthaul, introducing a fundamentally new infrastructure capability, i.e., distributed multi-point propagation measurement. Each \gls{AP} independently measures the \gls{CIR} to every \gls{UE}, from which a \gls{ToA} estimate and a distance bound can be derived. 
Conventional \gls{UWB} ranging hardware utilizes broad bandwidths (up to several GHz) across the 3.1–10.6 GHz spectrum. In contrast, the \gls{CFmMIMO} sounder operates at sub-6 GHz with a more limited bandwidth (tens to hundreds of MHz), resulting in a distance resolution of several meters \cite{9810941, ammar2022survey}. While this is coarser than \gls{UWB}, the availability of tens of spatially diverse \glspl{AP} opens a new detection paradigm: cooperative distance bounding, in which the intersection of several individual distance bounds jointly constrains the \gls{UE}'s location.

However, localization in wireless systems relies on measurements extracted from radio signals exchanged between a target node and a set of reference nodes. Depending on the positioning technique, \gls{AoA}, \gls{RSSI}, or time-delay information can be exploited~\cite{1458289}. Time-based approaches and in particular \gls{ToA} estimation, offer a key advantage, i.e., ranging accuracy improves with both SNR and signal bandwidth, making them well suited for wideband systems. However, ToA estimation of the first arriving path is sensitive to noise, multipath, obstacles and clock drift~\cite{4802191}. In dense multipath environments, the first path is often not the strongest, making its identification particularly challenging~\cite{8421288,10735656}.

Despite the security potential of \gls{CFmMIMO} infrastructure, existing \gls{DB} protocols have been exclusively designed for single-verifier architectures~\cite{7464808,7432025}. Comprehensive survey in~\cite{ammar2022survey} covers many aspects of \gls{CFmMIMO} such as the architecture, channel estimation, resource allocation and scalability, but the physical layer security and in particular distance fraud attacks remain largely unaddressed. Furthermore, most existing \gls{DB}-based works rely on dedicated \gls{UWB} hardware or purely theoretical channel models~\cite{8418584,6994024}, without experimental validation in realistic wideband \gls{MIMO} environments. This paper addresses the issue of relay attack detection in \gls{CFmMIMO} networks and has been validated using real sub-6 GHz channel measurements covering indoor and outdoor deployment scenarios. We introduce \gls{MA-CDB}, a \gls{DB} framework designed for \gls{CFmMIMO} networks that extracts a coordinate-free ranging excess proxy from the \gls{CIR} of each \gls{AP}-\gls{UE} link and fuses these excesses into a global score statistic via \gls{SNR}-weighted average combination. A relay attacker positioned at a given offset from the claimed \gls{UE} location causes a systematic downward shift in several per-\gls{AP} scores simultaneously, which the hypothesis test detects. The proposed framework is validated on the \gls{MaMIMOSA} sub-6~GHz measurement campaign~\cite{nixarlidis2026eucap}.

The main contributions of this work are summarized as follows:
\begin{itemize}
    \item We propose \gls{MA-CDB}, a \gls{DB} framework for \gls{CFmMIMO} networks operating without \gls{UE} or \gls{AP} coordinate knowledge, using only the per-link \gls{CIR} and \gls{SNR}.
    \item We develop a probabilistic distance bound model based on a leading-edge \gls{CIR}-based \gls{ToA} estimator, an exponential \gls{NLoS} ranging excess and a Cram\'er-Rao-derived rate parameter calibrated with real measurement data. 
    \item We evaluate three AP selection strategies and show that top-$K$ SNR links selection performs better than SNR-threshold approach and both consistently outperforming the link diversity approach.
    \item We validate the framework on the \gls{MaMIMOSA} dataset in indoor, outdoor and mixed scenarios, demonstrating that attacker offsets greater than 10\,m are reliably detected with low false alarm rate.
\end{itemize}

The remainder of this work is organized as follows: Section~\ref{sec:system} presents the system model, the \gls{ToA} extraction and establishes the probabilistic distance bound model. Section~\ref{sec:cooperative} introduces the cooperative framework, hypothesis test and analyzes \gls{AP} selection strategies. Section~\ref{sec:results} reports experimental results and Section~\ref{sec:conclusion} concludes and sets forth our future perspectives.

\section{System Model and ToA Extraction}
\label{sec:system}

We consider a \gls{CFmMIMO} network with $M$ \glspl{AP} indexed $m\in\{1,\ldots,M\}$, each equipped with $N_t$ antennas, and $K$ \glspl{UE} indexed $k\in\{1,\ldots,K\}$, each with $N_r$ antennas. The true physical distance between \gls{AP} $m$ and \gls{UE} $k$ is denoted $d_{m,k}$. Neither \gls{AP} nor \gls{UE} positions are assumed 
known to the detection framework. All processing relies exclusively on the measured \gls{CIR} and \gls{SNR}. In \gls{MA-CDB}, \gls{UE} $k$ (the prover) claims to be at some location. The network (distributed verifier) must decide whether this claim is consistent with \gls{CIR} measurements from a selected \gls{AP} subset $\mathcal{S}\subseteq \{1,\ldots,M\}$. $\mathbf{H}_{m,k,s}^{(n_r,n_t)}$ denotes the transfer function between \gls{AP} $m$ and \gls{UE} $k$ for antennas $n_r$ and $n_t$ during \gls{OFDM} symbol $s$. The wideband channel is averaged over $N_\text{ofdm}$ symbols to reduce noise, yielding
\begin{equation}
\tilde{\mathbf{H}}_{m,k}^{(n_r,n_t)} =
\frac{1}{N_\text{ofdm}}\sum_{s=1}^{N_\text{ofdm}}\mathbf{H}_{m,k,s}^{(n_r,n_t)},
\end{equation}
with $\tilde{\mathbf{H}}_{m,k}^{(n_r,n_t)} \in\mathbb{C}^{N_f\times 1}$, where $N_f$ is the number of subcarriers and $s \in \{1,\dots,N_\text{ofdm}\}$.
The \gls{CIR} is obtained as $h_{m,k}^{(n_r,n_t)}[n] =
\mathrm{IDFT}\{\tilde{\mathbf{H}}_{m,k}^{(n_r,n_t)}\}[n]$, for $n=1,\dots,N_f$. The per-link average \gls{SNR}, computed over all subcarriers and antenna pairs $(n_r, n_t)$, is estimated as 
$\widehat{\mathrm{SNR}}_{m,k} = (P_s-P_b)/P_b$, where $P_s$ is the total \gls{CIR} signal power and $P_b$ the noise floor estimated from samples beyond the coherence window. The bandwidth $B$ determines the delay and distance resolutions $\Delta\tau = 1/B$ and $\Delta d = c/B$.

The ToA is estimated via a leading-edge detector. For each Tx antenna $n_t$, the first \gls{CIR} sample exceeding a fraction $\alpha$ of the peak amplitude is identified as the earliest arrival, and the distance bound is obtained
by averaging over all $N_t$ Tx antennas:
\begin{equation}
    \hat{d}_{m,k}\!=\!\frac{c}{N_t B}
    \!\sum_{n_t=1}^{N_t}\!\min\!\left\{n\!:\!|h_{m,k}^{(n_r,n_t)}[n]|
    \!\geq\! \alpha \max_i|h_{m,k}^{(n_r,n_t)}[i]|\right\}.
    \label{eq:dbound}
\end{equation}
Under sufficient \gls{SNR}, the leading-edge index corresponds to the earliest multipath component, whose propagation length is at least $d_{m,k}$. For \gls{LoS}, this is the direct path. For \gls{NLoS}, it indicates a reflected path. Thus $\hat{d}_{m,k}\geq d_{m,k}$ holds with high probability when the \gls{NLoS} bias dominates the measurement noise. At low SNR, noise-induced early peaks may cause $\hat{d}_{m,k}<d_{m,k}$, which is negligible in the dense \gls{NLoS} campus environment considered here.


Following Eq.~\eqref{eq:dbound}, the measured distance decomposes as $\hat{d}_{m,k} = d_{m,k} + b_{m,k} + n_{m,k}$~\cite{5208736}, where $b_{m,k}\geq 0$ is the \gls{NLoS} range bias~\cite{8421288} and $n_{m,k}\sim\mathcal{N}(0,\sigma_{m,k}^2)$ is additive measurement noise, where $\sigma_{m,k}^2$ is the noise variance. The total ranging excess $\epsilon_{m,k} = b_{m,k} + n_{m,k}$, which is non-negative when the \gls{NLoS} bias dominates the measurement noise ($b_{m,k}\gg\sigma_{m,k}$), is modelled as exponentially 
distributed, $\epsilon_{m,k}\sim\mathrm{Exp(\lambda_{m,k})}$ with rate parameter $\lambda_{m,k}$, since the exponential is the maximum-entropy distribution on $[0,+\infty)$ and arises naturally from Poisson-distributed scattering 
geometries~\cite{molisch2012wireless,5208736}. Its \gls{CDF} is $P(\epsilon_{m,k}\leq\xi) = 1-e^{-\lambda_{m,k}\xi}$, with mean $1/ \lambda_{m,k}$, where larger $\lambda_{m,k}$ implies tighter bounds.
\begin{figure}[t]
\centering
\includegraphics[width=0.9\linewidth]{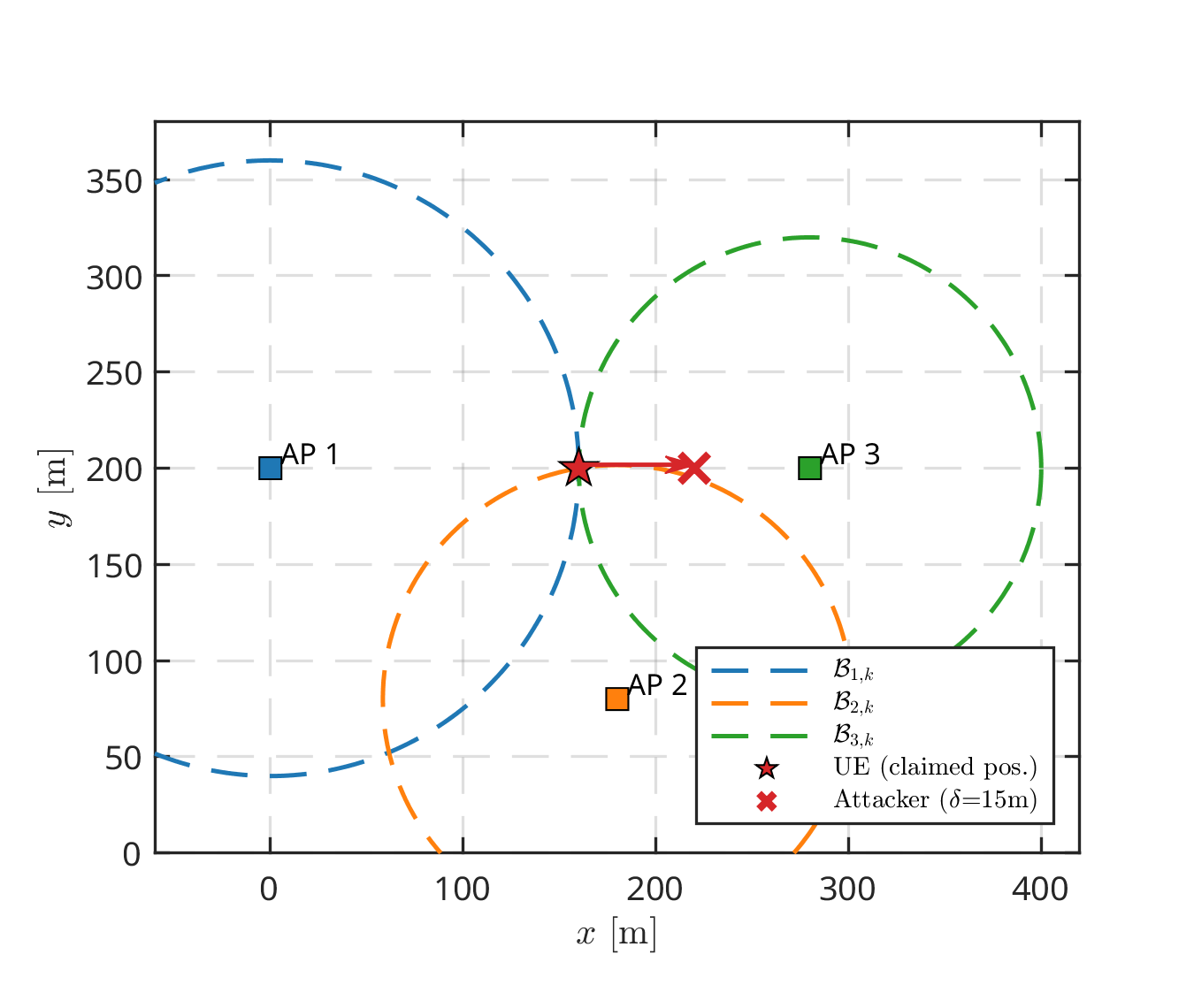}
\caption{MA-CDB system model. Each \gls{AP} measures a distance bound $\hat{d}_{m,k}$ via CIR-based ToA. The central unit (CU) fuses the bounds into $\mathcal{R}_k(\mathcal{S})=\bigcap_{m\in\mathcal{S}}\mathcal{B}_{m,k}$
and issues an accept/alert decision. A relay attacker displaced by $\delta$ is detected when its bounds fall outside $\mathcal{R}_k(\mathcal{S})$.}
\label{fig:system_model}
\end{figure}
\setlength{\textfloatsep}{0pt}
The rate parameter $\lambda_{m,k}$ links bound tightness to SNR via the \gls{CRLB}. For a flat-spectrum signal of bandwidth $B$ with linear SNR $\rho_{m,k}$, the \gls{RMS} bandwidth is $B_\mathrm{rms}^2 = B^2/12$~\cite{1458289}, giving the minimum ranging standard deviation $\sigma_d^\mathrm{CRLB} = c\sqrt{6}/(2\pi B\sqrt{\rho_{m,k}})$~\cite{1458289,8421288}. In \gls{NLoS} environments, actual errors exceed this bound by a factor $\kappa\gg 1$, so $\sigma_d^\mathrm{NLoS} =
\kappa\,\sigma_d^\mathrm{CRLB}$. By setting $1/\lambda_{m,k} =
\sigma_d^\mathrm{NLoS}$, it yields:
\begin{equation}
    \lambda_{m,k} = \frac{2\pi B\sqrt{\widehat{\mathrm{SNR}}_{m,k}}}
    {c\sqrt{6}\,\kappa},
    \label{eq:lambda}
\end{equation}
where $\kappa$ is a calibration factor determined as
$\kappa = \mathrm{median}(\epsilon_{m,k})/\mathrm{median}(\sigma_d^\mathrm{CR})$,
with the median taken over all valid AP-UE links.

Since $d_{m,k}$ is unknown, $\epsilon_{m,k}$ cannot be directly  calculated. Instead, for each AP $m$, we define the coordinate-free  ranging excess proxy as $\epsilon_{m,k} = \hat{d}_{m,k} - 
\hat{d}_{m}^\mathrm{ref}$, where $\hat{d}_{m}^\mathrm{ref} = \mathrm{median}_{k'\in\{1,\dots,K\}}(\hat{d}_{m,k'})$ is the median distance bound computed over all $K$ UE positions for AP $m$, with $k'$ indexing all UEs independently of the UE of interest $k$. This proxy captures the NLoS excess relative to a typical position without any coordinate knowledge.
\section{MA-CDB: Cooperative Framework and Detection}
\label{sec:cooperative}

As illustrated in Fig.~\ref{fig:system_model}, each AP $m\in\mathcal{S}$ defines a feasibility ball $\mathcal{B}_{m,k} = \{\mathbf{p}\in\mathbb{R}^2:
\|\mathbf{p}-\mathbf{p}_m\|_2 \leq\hat{d}_{m,k}\}$, where $\mathbf{p}$  denotes a candidate position in the 2D plane and $\mathbf{p}_m$ the known location of AP $m$, and the cooperative feasibility region is  their intersection $\mathcal{R}_k(\mathcal{S}) = \bigcap_{m\in\mathcal{S}}\mathcal{B}_{m,k}$. This geometric construction motivates the cooperative gain but is not computed explicitly. The detection relies solely on the coordinate-free score statistic of Eq.~\eqref{eq:score}.
Since each ball is convex, the intersection can only shrink when APs are added, $\mathcal{R}_k(\mathcal{S}')\subseteq\mathcal{R}_k(\mathcal{S})$
for $\mathcal{S}'\supseteq\mathcal{S}$, providing the theoretical basis for cooperative gain. In practice, however, adding low-SNR APs introduces noisy normalized residuals that increase score variance, so the effective detection gain saturates and may degrade beyond an optimal subset size.

MA-CDB is formalized as a binary hypothesis test between $\mathcal{H}_0$
(legitimate UE) and $\mathcal{H}_1$ (relay attacker at offset $\delta>0$).
For each AP $m\in\mathcal{S}$, the normalized per-AP residual is
$(\epsilon_{m,k}+\nu_{m,k})/\hat{\sigma}_{m,k}$, where
$\nu_{m,k}\sim\mathcal{N}(0,\hat{\sigma}_{m,k}^2)$ is the noise on the ranging excess proxy, which is distinct from the physical measurement noise $n_{m,k}\sim\mathcal{N}(0,\sigma_{m,k}^2)$ in the distance decomposition. While $\sigma_{m,k}$ is linked to SNR through the \gls{CRLB} as $\sigma_{m,k} = \sigma_d^\mathrm{CRLB}$, the proxy noise $\hat{\sigma}_{m,k}$ additionally captures the uncertainty of the reference bound $\hat{d}_m^\mathrm{ref}$ and is therefore estimated empirically. The proxy residuals $\epsilon_{m,k} -
\mathrm{median}_{k'}(\epsilon_{m,k'})$ are binned by
$\widehat{\mathrm{SNR}}_{m,k}$ and the standard deviation per bin is fitted to a log-linear model, yielding $\hat{\sigma}_{m,k}$ as a function of SNR. By denoting $|\mathcal{S}|$, the cardinal of $\mathcal{S}$, the global score is the mean of these normalized per-AP residuals:
\begin{equation}
    S_k = \frac{1}{|\mathcal{S}|}\sum_{m\in\mathcal{S}}
    \frac{\epsilon_{m,k}+\nu_{m,k}}{\hat{\sigma}_{m,k}},
    \label{eq:score}
\end{equation}
which aggregates normalized residuals across all selected APs. The false
alarm and detection probabilities at threshold $\eta$ are
$P_{FA}(\eta) = P(S_k<\eta\mid\mathcal{H}_0)$
and $P_D(\eta) = P(S_k<\eta\mid\mathcal{H}_1)$, respectively. Under $\mathcal{H}_1$,
the attacker's offset $\delta$ may shift several bounds by approximately $\delta$, producing a downward shift in the score: $S_k^{(1)}\approx S_k^{(0)}-\delta/\hat{\sigma}_{m,k}$. The detector rejects $\mathcal{H}_0$ when $S_k<\eta$.

Each term $\epsilon_{m,k} = b_{m,k}+n_{m,k}$ follows an exponentially
modified Gaussian (EMG) distribution~\cite{8902946,grushka1972characterization}
with mean $1/\lambda_{m,k}$ and variance $1/\lambda_{m,k}^2+\sigma_{m,k}^2$.
Under equal weights and \gls{i.i.d.} links ($\lambda_{m,k}=\lambda$,
$\hat{\sigma}_{m,k}=\hat{\sigma}$), the detection SNR of the score
test scales linearly with $|\mathcal{S}|$:
\begin{equation}
    \mathrm{SNR}_\mathrm{test} =
    \frac{\delta^2}{1/\lambda^2+\hat{\sigma}^2}\cdot|\mathcal{S}|,
    \label{eq:snr_test}
\end{equation}
proving that detection improves with the number of cooperating APs through variance reduction of the global score. The attacker success probability
$P_\mathrm{succ}(\delta)=1-P_D(\eta^*)\to 0$ as $\delta\to\infty$, confirming strong detection for sufficiently displaced attackers, where $\eta^*$ is the optimal threshold. While Eq.~\eqref{eq:snr_test} predicts linear scaling under ideal \gls{i.i.d.} conditions, practical deployments deviate due to heterogeneous SNR and the inclusion of low-quality links, leading to saturation and eventual performance degradation.

The choice of $\mathcal{S}$ affects both the feasibility region volume and the detection SNR. Three strategies are
evaluated: S1 (Top-$K$ SNR) selects the $K$ APs with highest
SNR, $\mathcal{S}_1 = \arg\max_{|\mathcal{S}|=K}\sum_{m\in\mathcal{S}}
\widehat{\mathrm{SNR}}_{m,k}$, maximizing the sum of $\lambda_{m,k}$ values but potentially clustering APs spatially. S2 (SNR threshold) selects all APs above a threshold $\gamma$,
$\mathcal{S}_2(\gamma) = \{m:\widehat{\mathrm{SNR}}_{m,k}\geq\gamma\}$. Unlike S1, S2 adapts to the UE's environment and naturally promotes geometric diversity.
S3 ($\lambda$-Diversity) greedily builds $\mathcal{S}$ by iteratively adding the AP that maximizes its minimum $\lambda$-distance to the already selected set:
\begin{equation*}
m^* = \arg\max_{m\notin\mathcal{S}}\;\min_{m'\in\mathcal{S}}
|\lambda_{m,k}-\lambda_{m',k}|,
\end{equation*}
where $m'$ indexes APs already in $\mathcal{S}$ and $m^*$ is the newly selected AP at each iteration. This promotes heterogeneous bound tightness without requiring AP coordinate knowledge.

\section{Experimental Results}
\label{sec:results}

\begin{figure}[t]
    \centering
    \includegraphics[width=\columnwidth, height = 11.5cm]{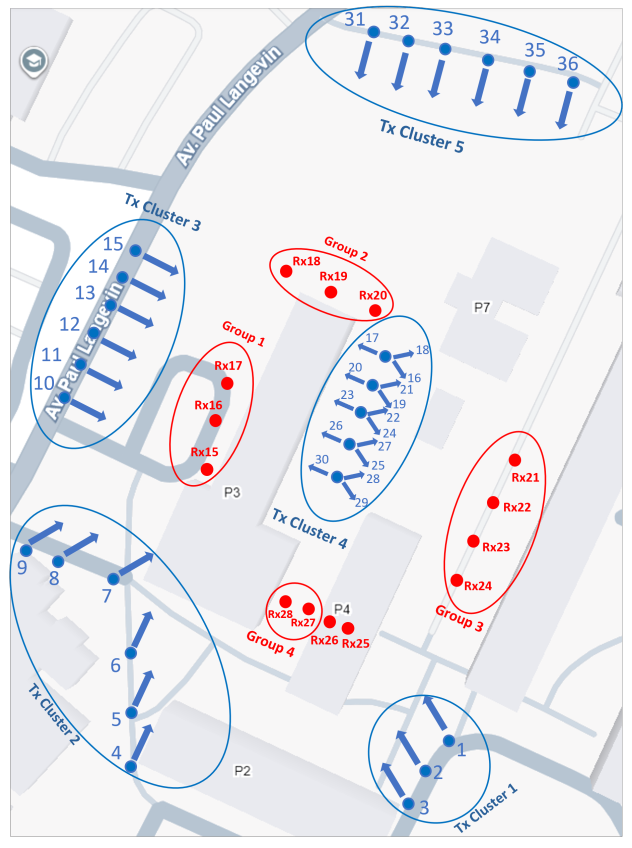}
    \caption{Campus map of the University of Lille (Villeneuve d'Ascq)
    showing the MaMIMOSA measurement layout. Blue markers with arrows
    indicate the 36 Tx (AP) positions organized into five clusters along
    the campus boundary and central area; arrow direction indicates array
    orientation. Red markers indicate the 33 Rx (UE) positions: outdoor
    groups (Group\,1-4, circled in red) and indoor positions distributed
    across multiple floors of buildings P3 and P4.}
    \label{fig:campus}
\end{figure}

The MaMIMOSA campaign~\cite{nixarlidis2026eucap} was conducted on the
scientific campus of the University of Lille in Villeneuve d'Ascq, covering
an area of approximately $160 \text{\,m} \times280$\,m. The campaign deploys the
MaMIMOSA sub-6\,GHz channel sounder operating at 5.93\,GHz with 80\,MHz
bandwidth. The \gls{MaMIMOSA} sounder is designed to provide absolute propagation
delay estimation by utilizing independent high-precision time references.
The system employs PRS10 10\,MHz Rubidium Oscillators at both the transmitter
and receiver sides. Prior to the measurements, a reference signal
synchronization procedure is executed to temporally align the two RF chains,
which is an essential step to guarantee the initial coherence of the system.
The transmitter is a 64-element patch antenna array ($8\times8$, 6.5\,dBi
gain) sequentially positioned at $M=36$ distinct sites distributed across
the campus perimeter and central area, emulating 36 virtual APs each with
$N_t=64$ Tx antennas. The receiver is a mobile cart equipped with $N_r=8$
omnidirectional antennas (2\,dBi gain), moved to $N_\mathrm{Rx}=33$
positions spanning multiple floors of buildings P3 and P4 (21 indoor
positions) and various outdoor locations grouped into four geographical
clusters (12 outdoor positions), as illustrated in Fig.~\ref{fig:campus}.
The measurement signal uses OFDM with $N_f=818$ active subcarriers and
$\Delta f=97.8$\,kHz spacing, and 5 OFDM symbol blocks are averaged per
link to reduce noise. This yields 1188 AP-UE links in total,
reflecting the heterogeneous propagation
conditions from deep indoor NLoS to open outdoor NLoS and LoS paths. Key simulation
parameters are listed in Table~\ref{tab:params}.

\begin{figure}[t]
    \centering
    \includegraphics[width=\columnwidth]{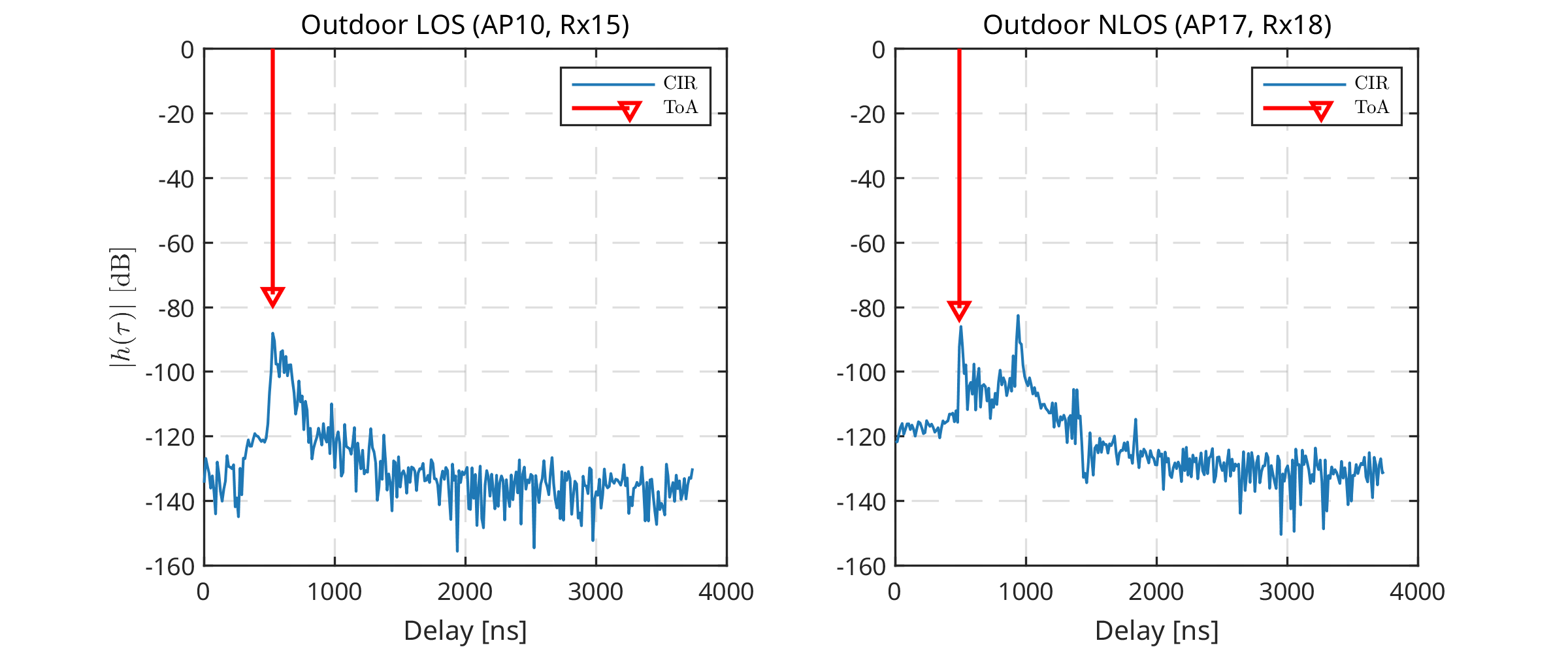}
    \caption{CIR magnitude for a LoS link (AP10, Rx15, left) and an outdoor NLoS link (AP17, Rx18, right).}
    \label{fig:cir}
\end{figure}

\begin{table}[t]
\centering\small
\caption{System and Simulation Parameters}
\label{tab:params}
\renewcommand{\arraystretch}{1.15}
\begin{tabular}{lll}
\toprule
\textbf{Parameter} & \textbf{Symbol} & \textbf{Value}\\
\midrule
Carrier freq.\ / Bandwidth & $f_c$ / $B$ & 5.93\,GHz / 80\,MHz\\
Subcarriers / spacing      & $N_f$ / $\Delta f$ & 818 / 97.8\,kHz\\
Distance resolution        & $\Delta d$  & $\approx$3.75\,m\\
OFDM symbols averaged      & $N_\mathrm{ofdm}$ & 5\\
APs / Tx antennas          & $M$ / $N_t$ & 36 / 64\\
Rx positions / antennas    & $N_\mathrm{Rx}$ / $N_r$ & 33 / 8\\
SNR range                  & ---         & $[-10.0,+28.1]$\,dB\\
NLoS factor / median $1/\lambda$ & $\kappa$ / --- & calibrated from data\\
Attacker offsets           & $\delta$    & $\{1,2,3,4\}\times\Delta d$\,m\\
AP subset sizes            & $|\mathcal{S}|$ & $\{1,2,4,8,16,36\}$\\
S2 thresholds              & $\gamma$    & $\{10,15,20\}$\,dB\\
\bottomrule
\end{tabular}
\end{table}
\setlength{\textfloatsep}{0pt}
Fig.~\ref{fig:cir} shows representative CIR profiles for two outdoor links
extracted from the MaMIMOSA dataset. In the LoS case (AP10, Rx15), the
leading edge of the CIR coincides with the dominant peak, and the ToA
estimator correctly identifies the direct path. In the NLoS case (AP17,
Rx18), two peaks of comparable amplitude are visible. The second peak
carries slightly more energy than the first, which illustrates a fundamental
challenge of ToA estimation in dense multipath environments: the strongest
path is not necessarily the earliest, and a simple peak detector would
overestimate the distance. The leading-edge detector of Eq.~\eqref{eq:dbound}
mitigates this by identifying the first CIR sample exceeding a fraction $\alpha = 0.3$ of the highest peak.

\begin{figure}[t]
    \centering
    \includegraphics[width=\columnwidth]{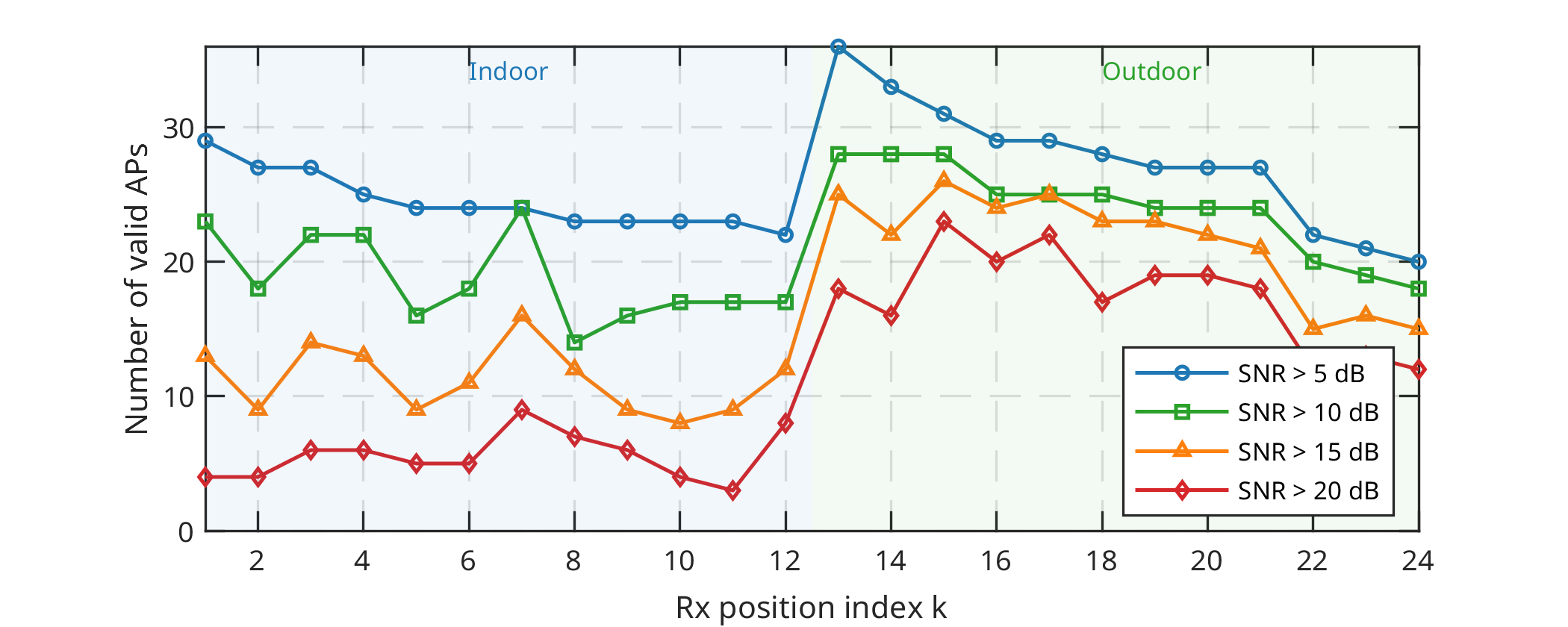}
    \caption{Number of APs satisfying SNR\,$>\,\gamma$ for each of the
    33 Rx positions and four thresholds $\gamma\in\{5,10,15,20\}$\,dB.
    The shaded regions delimit indoor (left) and outdoor (right) subsets.
    Outdoor positions consistently yield more valid APs, while indoor
    positions show large variability driven by building geometry and
    floor level.}
    \label{fig:valid_aps}
\end{figure}

Fig.~\ref{fig:valid_aps} shows the number of APs satisfying SNR thresholds of 5, 10, 15 and 20\,dB for each of 24 Rx positions. Outdoor positions consistently benefit from a larger pool of valid APs at every threshold, reflecting the superior propagation conditions in open areas. Indoor
positions exhibit high variability: some ground-floor positions in P3 surrounded by reinforced concrete walls have very few APs above 10\,dB, while others on upper floors achieve moderate coverage. 

\begin{figure}[t]
    \centering
    \includegraphics[width=\columnwidth]{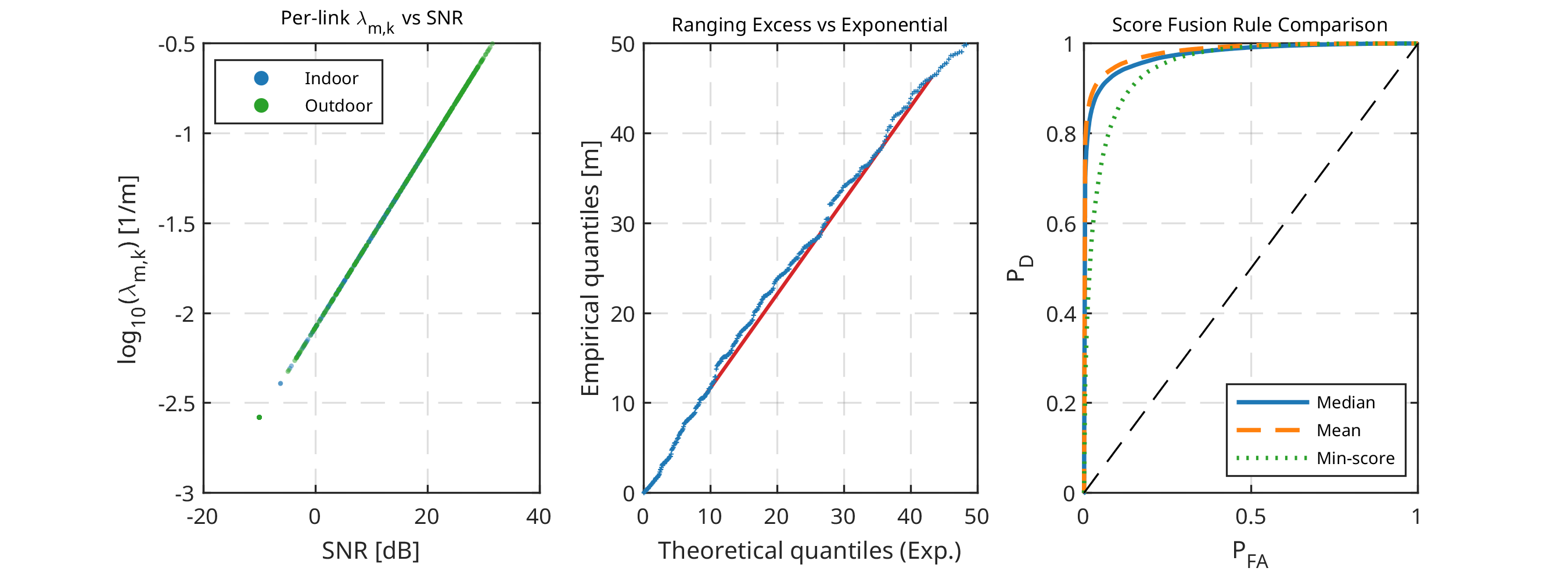}
    \caption{Left: per-link $\log_{10}(\lambda_{m,k})$ vs.\ SNR for indoor (blue) and outdoor (green) links, validating the Cram\'er-Rao calibration of $\kappa$. Center: Q-Q plot of the ranging excess proxy against a fitted exponential distribution, confirming the exponential model for the bulk of the data. Right: ROC comparison of median, mean, and min-score fusion rules; mean outperforms median, which shows better performance than min-score.}
    \label{fig:validation}
\end{figure}

Fig.~\ref{fig:validation} shows three complementary model validation results. The left panel confirms that $\log_{10}(\lambda_{m,k})$ scales linearly with SNR across all evaluated links, consistent with Eq.~\eqref{eq:lambda}. Outdoor links concentrate at higher SNR and larger $\lambda_{m,k}$, confirming tighter distance bounds under favorable propagation, while indoor links cluster at lower SNR and produce looser bounds. The center panel shows a \gls{Q-Q} plot of the empirical ranging excess proxy against a fitted exponential distribution which covers the bulk of the data. The close alignment with the reference line validates the exponential model assumed in Section~\ref{sec:system}. The right panel compares three score fusion rules. Mean fusion slightly performs better than median, which in turn outperforms min-score. Mean fusion is retained as the default rule since it achieves the highest statistical efficiency by exploiting all normalized residuals equally. Min-score fusion performs significantly worse: by retaining only the minimum normalized residual across selected APs, it is dominated by
whichever AP has the largest natural ranging excess rather than by the attacker-induced shift, producing a highly noisy test statistic that degrades further as $|\mathcal{S}|$ increases.

\begin{figure}[t]
    \centering
    \includegraphics[width=\columnwidth]{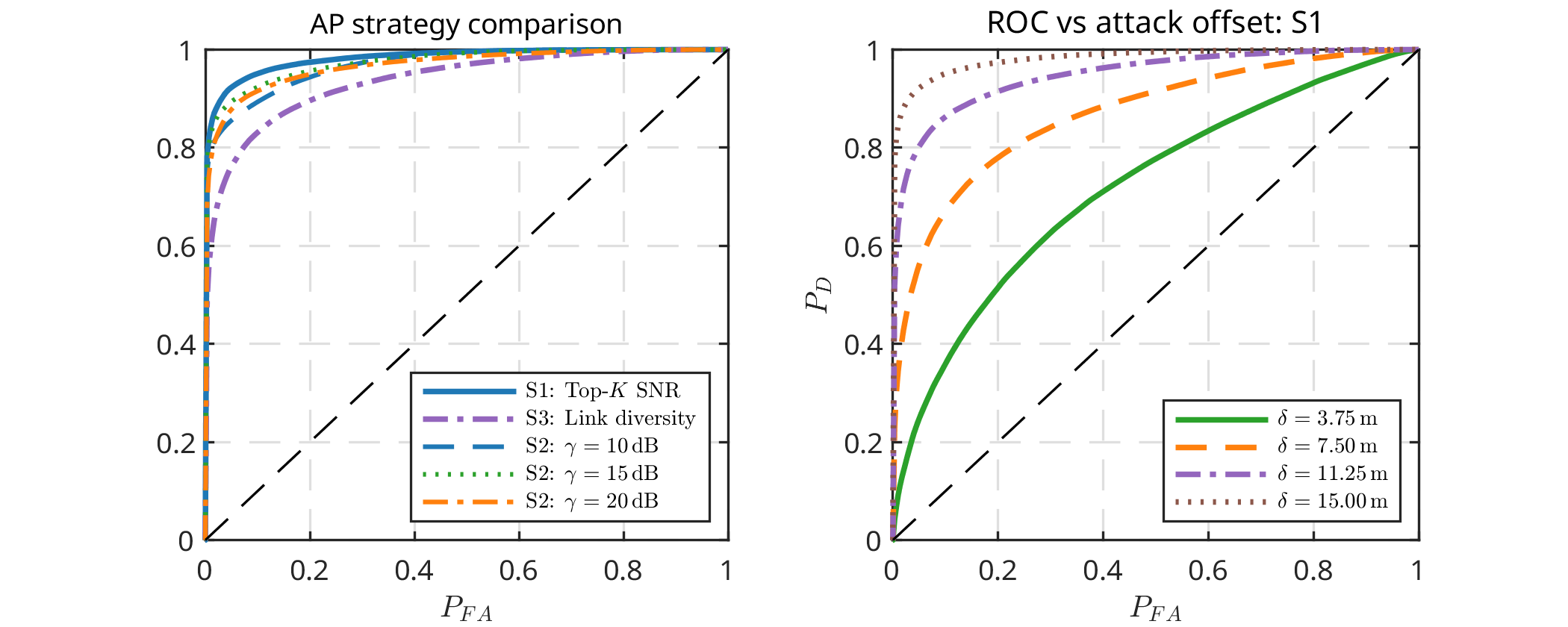}
    \caption{Left: ROC curves comparing AP selection strategies S1, S2, and S3 at $\delta=15$\,m and $|\mathcal{S}|=8$ for the mixed environment. S1 outperforms all variants of S2, which in turn achieve high detection accuracy while S3 ($\lambda$-diversity) shows a slightly poor accuracy due to inclusion of lower-SNR links. Right: ROC curves for $|\mathcal{S}|=8$ and $\delta\in\{1,2,3,4\}\times\Delta d$ under strategy S1. At $\delta=\Delta d=3.75$\,m the attacker is virtually undetectable, confirming the bandwidth-imposed resolution floor. Detection becomes reliable from $\delta=2\Delta d$ and is near-perfect at
    $\delta=4\Delta d=15$\,m.}
    \label{fig:roc_strat}
\end{figure}

Fig.~\ref{fig:roc_strat} compares the three AP selection strategies at
$\delta=15$\,m and $|\mathcal{S}|=8$ (left panel), alongside \gls{ROC} curves
for $|\mathcal{S}|=8$ across four attacker offsets (right panel). Regarding
strategy comparison, S1 and all three variants of S2 (SNR
threshold at $\gamma\in\{10,15,20\}$\,dB) perform very well with S1 being better. S3 is noticeably worse because by selecting APs with maximally heterogeneous rate parameters rather than highest SNR, it includes links with weaker measurement quality that degrade the global score. The moderate-threshold variants of S2 ($\gamma=15$
and $20$\,dB) match S1 closely, since at high SNR both strategies select largely overlapping AP sets. Regarding the effect of attacker offset, at $\delta=\Delta d$, detection remains weak with the \gls{ROC} curve lying close to the diagonal, confirming the fundamental physical limit
imposed by the sounder bandwidth. Performance improves substantially at
$\delta=2\Delta d\approx7.5$\,m and becomes strong at
$\delta=3\Delta d\approx11.25$\,m. At $\delta=4\Delta d=15$\,m, detection is highly accurate across all false alarm rates.

\begin{figure}[t]
    \centering
    \includegraphics[width=\columnwidth]{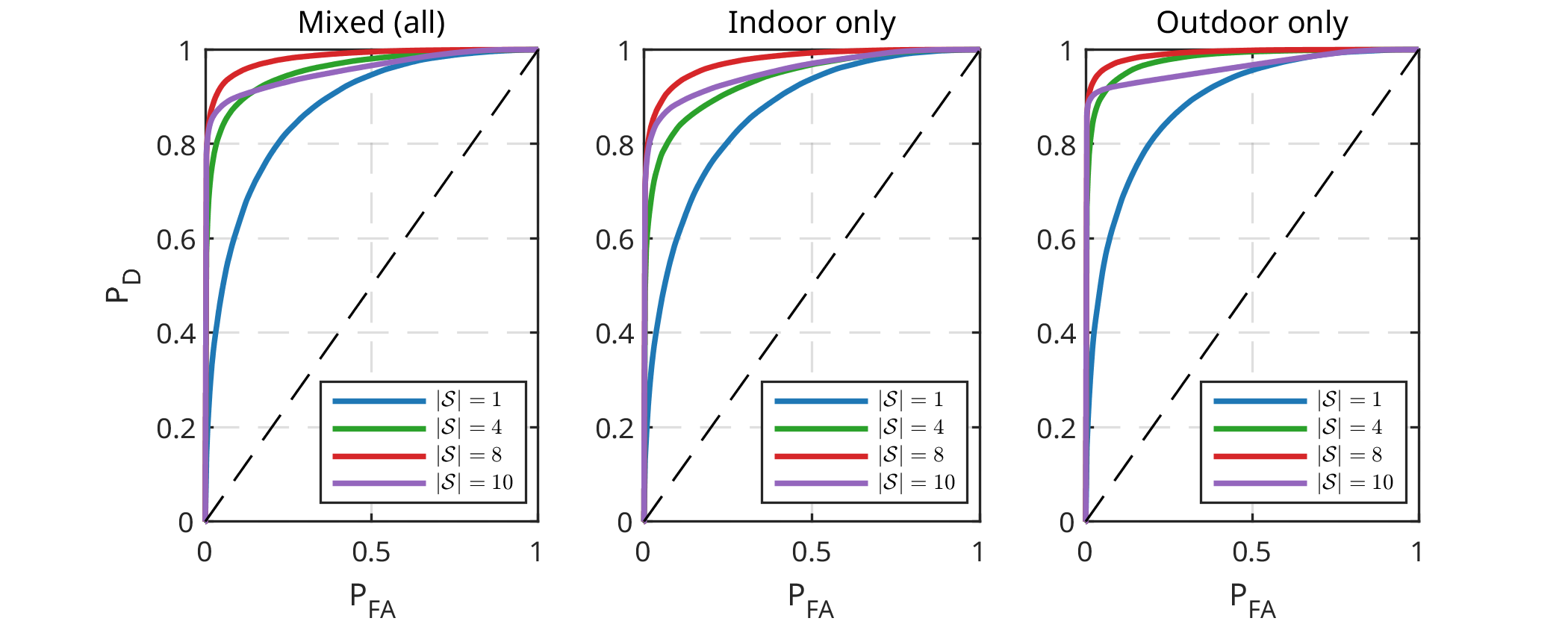}
    \caption{ROC curves for $|\mathcal{S}|\in\{1,4,8,16\}$ at $\delta=15$\,m across mixed, indoor-only and outdoor-only environments. Cooperative gain is consistent across all scenarios. They all saturate at $|\mathcal{S}| = 8$ before declining and the outdoor environment benefits from a stronger single-AP baseline due the higher SNRs.}
    \label{fig:roc_K}
\end{figure}

\begin{figure}[t]
    \centering
    \includegraphics[width=\columnwidth]{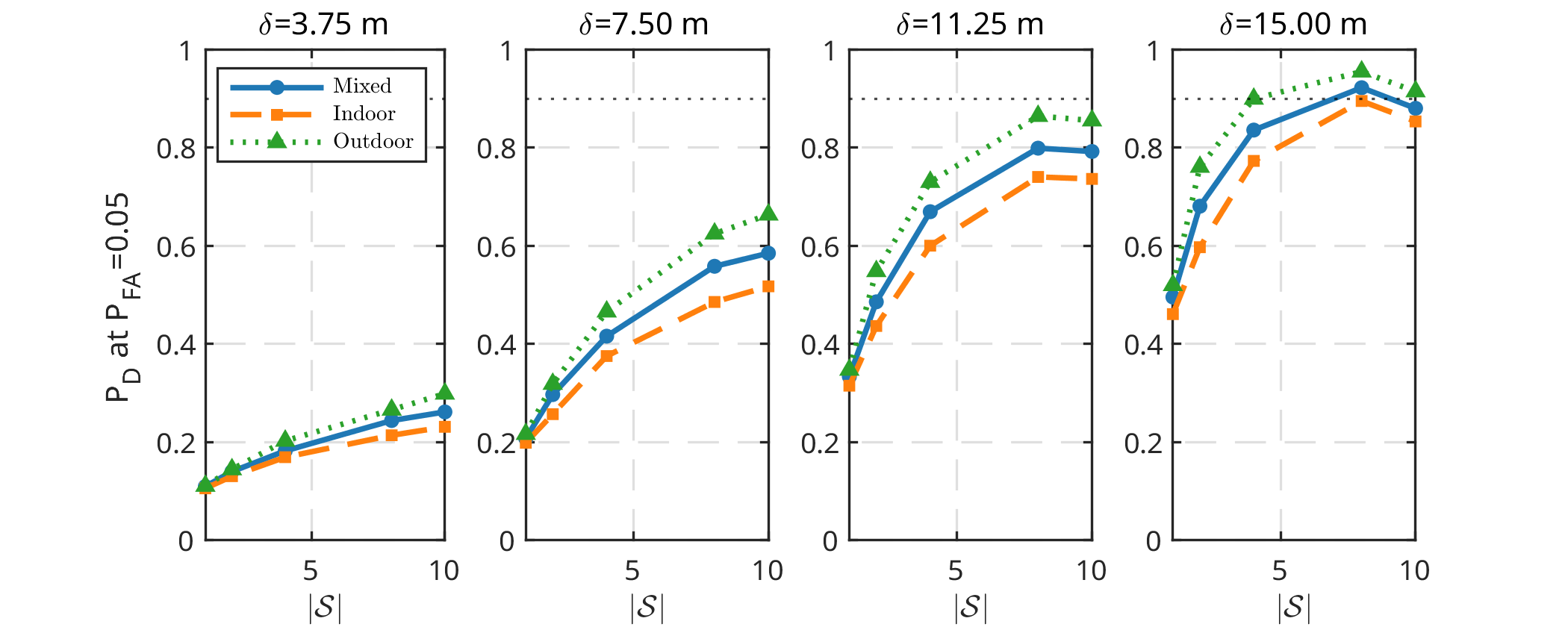}
    \caption{$P_D$ at $P_{FA}=0.05$ vs.\ $|\mathcal{S}|$ for
    $\delta\in\{1,2,3,4\}\times\Delta d$ across mixed, indoor and outdoor environments. The non-monotonicity at large $|\mathcal{S}|$ reflects variance inflation from low-SNR AP inclusion. At $\delta=\Delta d$ cooperative gain cannot overcome the fundamental resolution limit.}
    \label{fig:pd_vs_K}
\end{figure}

Fig.~\ref{fig:roc_K} compares ROC curves for
$|\mathcal{S}|\in\{1,4,8,16\}$ at \mbox{$\delta=15$\,m} across the mixed, indoor-only and outdoor-only scenarios. In all three environments, adding APs increases consistently the detection probability before declining. The indoor-only environment already achieves high detection at $|\mathcal{S}|=8$, owing to the rich multipath diversity that produces heterogeneous per-AP ranging excess profiles, before declining at $|\mathcal{S}|=16$. The outdoor-only
environment shows a stronger single-AP baseline driven by higher per-link SNR, with higher cooperative gain observed even at $|\mathcal{S}|=8$ before declining. The mixed environment exhibits intermediate behavior and saturates near $|\mathcal{S}|=8$.\\
Fig.~\ref{fig:pd_vs_K} reports $P_D$ at $P_{FA}=0.05$ as a function of $|\mathcal{S}|$ for all four attacker offsets and the three environments. At $\delta=4\Delta d=15$\,m, all environments reach $P_D\ge0.9$ with $|\mathcal{S}|\leq16$ APs, with oudoor achieving $P_D = 0.98$. The curves peak near $|\mathcal{S}|=8$ before declining. Once all high-SNR APs are included, adding low-SNR links increases score variance and marginally degrades the test statistic. At $\delta=\Delta d=3.75$\,m, $P_D$ remains well below 0.5 for all $|\mathcal{S}|$, confirming that the bandwidth-limited resolution floor cannot be overcome by cooperative
processing alone.
\section{Conclusion}
\label{sec:conclusion}

This work has introduced and experimentally validated MA-CDB, a relay attack detection framework for CFmMIMO networks, operating without AP or UE coordinate knowledge. The framework combines a leading-edge CIR-based ToA estimator, an exponential NLoS excess model with CRLB-derived rate parameter and SNR-weighted mean score fusion across cooperating APs. Validation on the MaMIMOSA dataset across indoor, outdoor and mixed scenarios shows that detection is physically bounded below by the sounder's distance resolution $\Delta d=c/B$ and that offsets above 10\,m are reliably detected with low false alarm rate. The cooperative gain scales with $|\mathcal{S}|$ before being saturated by adding low SNR links. In addition, top-$K$ SNR outperforms SNR-threshold AP selection, which in turn shows better performance than link diversity. Future work will extend MA-CDB to mobility scenarios.

\section*{Acknowledgement}
This work was partially funded by Horizon Europe SNS JU ROBUST-6G project under Grant Agreement No. 101139068, EU HORIZON-MSCA-SE TRACE-V2X project under Grant Agreement No. 101131204, and French National Research Agency under France 2030 program PEPR Networks of the Future Projects (NF-YACARI: ANR-22-PEFT-0005, NF-HiSec: ANR-22-PEFT-0008, NF-FOUNDS: ANR-22-PEFT-0009), ANR JCJC SecLoc project (ANR-24-CE45-3795), as well as the TalCyb Chair on Cybersecurity. 

\balance
\bibliographystyle{IEEEtran}
\bibliography{bibliography}

@article{8418584,
  author={Mauw, Sjouke and Smith, Zach and Toro-Pozo, Jorge and Trujillo-Rasua, Rolando},
  journal={IEEE Symposium on Security and Privacy (SP)}, 
  title={Distance-Bounding Protocols: Verification Without Time and Location}, 
  year={2018},
  volume={},
  number={},
  pages={549-566}}

@ARTICLE{ngo2017cellfree,
  author={Ngo, Hien Quoc and Ashikhmin, Alexei and Yang, Hong and Larsson, Erik G. and Marzetta, Thomas L.},
  journal={IEEE Transactions on Wireless Communications}, 
  title={Cell-Free Massive MIMO Versus Small Cells}, 
  year={2017},
  volume={16},
  number={3},
  pages={1834-1850}}

@article{demir2021foundations,
  author    = {Demir, {\"O}zlem Tu{\u g}fe and Bj{\"o}rnson, Emil and
               Sanguinetti, Luca},
  title     = {Foundations of User-Centric Cell-Free Massive {MIMO}},
  journal   = {Foundations and Trends in Signal Processing},
  volume    = {14},
  number    = {3--4},
  pages     = {162--472},
  year      = {2021}
}

@article{ammar2022survey,
  author    = {Ammar, Hasan A. and Adve, Raviraj and Shahbazpanahi, Shahram and
               Boudreau, Gary and Srinivas, Kothapalli V.},
  title     = {User-Centric Cell-Free Massive {MIMO} Networks: {A} Survey of
               Opportunities, Challenges and Solutions},
  journal   = {{IEEE} Communications Surveys \& Tutorials},
  volume    = {24},
  number    = {1},
  pages     = {611--652},
  year      = {2022}
}

@article{nixarlidis2026eucap,
  author    = {Nixarlidis, D. G. and Zongo, A. R. and Picquet, V. and Laly, P. and Gaillot, D. P. and Farah, J. and Simon, E. P.},
  title     = {Sub-6 {GHz} Channel Measurements in Cell-Free Networks with the {MaMIMOSA} Channel Sounder},
  journal = {20th European Conference on Antennas and Propagation (EuCAP)},
  year      = {2026}
}

@book{molisch2012wireless,
  author    = {Molisch, Andreas F.},
  title     = {Wireless Communications},
  edition   = {2nd},
  publisher = {Wiley-IEEE Press},
  year      = {2012}
}

@article{grushka1972characterization,
  author  = {Grushka, Eli},
  title   = {Characterization of Exponentially Modified {Gaussian} Peaks
             in Chromatography},
  journal = {Analytical Chemistry},
  volume  = {44},
  number  = {11},
  pages   = {1733--1738},
  year    = {1972}
}

@article{avoine2011security,
  author  = {Avoine, Gildas and Bingöl, Muhammed Ali and Kardaş, Süleyman
             and Lauradoux, Cédric and Martin, Benjamin},
  title   = {A Framework for Analyzing {RFID} Distance Bounding Protocols},
  journal = {Journal of Computer Security},
  volume  = {19},
  number  = {2},
  pages   = {289--317},
  year    = {2011}
}

@article{6994024,
  author={Entezari, Rahim and Bahramgiri, Hossein and Tajamolian, Mahnaz},
  journal={11th International ISC Conference on Information Security and Cryptology}, 
  title={A mafia and distance fraud high-resistance {RFID} distance bounding protocol}, 
  year={2014},
  volume={},
  number={},
  pages={67-72}}

@ARTICLE{5208736,
  author={Guvenc, Ismail and Chong, Chia-Chin},
  journal={IEEE Communications Surveys \& Tutorials}, 
  title={A Survey on {TOA} Based Wireless Localization and {NLOS} Mitigation Techniques}, 
  year={2009},
  volume={11},
  number={3},
  pages={107-124}}

@ARTICLE{8421288,
  author={Win, Moe Z. and Shen, Yuan and Dai, Wenhan},
  journal={Proceedings of the IEEE}, 
  title={A Theoretical Foundation of Network Localization and Navigation}, 
  year={2018},
  volume={106},
  number={7},
  pages={1136-1165}}

@ARTICLE{1458289,
  author={Gezici, S. and Zhi Tian and Giannakis, G.B. and Kobayashi, H. and Molisch, A.F. and Poor, H.V. and Sahinoglu, Z.},
  journal={IEEE Signal Processing Magazine}, 
  title={Localization via ultra-wideband radios: a look at positioning aspects for future sensor networks}, 
  year={2005},
  volume={22},
  number={4},
  pages={70-84}}

@article{7740367,
  author={Miri, Jamel and Nsiri, Bechir and Bouallegue, Ridha},
  journal={2016 6th International Conference on IT Convergence and Security (ICITCS)}, 
  title={Secure Distance Bounding Protocol on TH-UWB}, 
  year={2016},
  volume={},
  number={},
  pages={1-5}}

@ARTICLE{7464808,
  author={Karlsson, Christoffer and Mitrokotsa, Aikaterini},
  journal={IEEE Communications Letters}, 
  title={Grouping-Proof-Distance-Bounding Protocols: Keep All Your Friends Close}, 
  year={2016},
  volume={20},
  number={7},
  pages={1365-1368}}

@ARTICLE{7432025, 
  author={Compagno, Alberto and Conti, Mauro and D’Amico, Antonio Alberto and Dini, Gianluca and Perazzo, Pericle and Taponecco, Lorenzo},
  journal={IEEE Transactions on Information Forensics and Security}, 
  title={Modeling Enlargement Attacks Against UWB Distance Bounding Protocols}, 
  year={2016},
  volume={11},
  number={7},
  pages={1565-1577}}

@article{10735656,
  author={Nkrow, Raphael E. and Boshoff, Dutliff and Silva, Bruno J. and Liu, Zhe and Hancke, Gerhard P.},
  journal={2024 IEEE Conference on Communications and Network Security (CNS)}, 
  title={Building ToF Resiliency Into UWB-Based Secure Distance Bounding Protocols}, 
  year={2024},
  volume={},
  number={},
  pages={1-9}}

@ARTICLE{4802191,
  author={Dardari, Davide and Conti, Andrea and Ferner, Ulric and Giorgetti, Andrea and Win, Moe Z.},
  journal={Proceedings of the IEEE}, 
  title={Ranging With Ultrawide Bandwidth Signals in Multipath Environments}, 
  year={2009},
  volume={97},
  number={2},
  pages={404-426}}

@article{8902946,
  author={Gori, Julien and Rioul, Olivier},
  journal={2019 27th European Signal Processing Conference (EUSIPCO)}, 
  title={Regression to a Linear Lower Bound With Outliers: An Exponentially Modified Gaussian Noise Model}, 
  year={2019},
  volume={},
  number={},
  pages={1-5},
}

@ARTICLE{9810941,
  author={Coppens, Dieter and Shahid, Adnan and Lemey, Sam and Van Herbruggen, Ben and Marshall, Chris and De Poorter, Eli},
  journal={IEEE Access}, 
  title={An Overview of {UWB} Standards and Organizations ({IEEE} 802.15.4, {FiRa}, {Apple}): Interoperability Aspects and Future Research Directions}, 
  year={2022},
  volume={10},
  number={},
  pages={70219-70241}}

\end{document}